# Automating AI Incident Management: The ASPIRE Framework for Standardized Response in Critical Infrastructure

Avinash Agarwal[*1] and Manisha J. Nene[2]

[1]*Department of Telecommunications, Ministry of Communications, India*
[2]*Defence Institute of Advanced Technology, Ministry of Defence, India*

*Abstract*—Artificial Intelligence (AI) is increasingly embedded in critical infrastructure and core organizational processes. However, most incident response mechanisms remain reactive, manual, and poorly suited to AI-specific failures. This gap creates operational, regulatory, and managerial risks for organizations that rely on automated systems. This article introduces the ASPIRE framework, *Automated and Standardized Playbooks for AI Incident Response based on Evidence*, which provides engineering and technology managers with a structured, evidence-driven method for developing consistent responses to AI incidents. The framework demonstrates how historical incident data can be transformed into actionable, repeatable guidance that supports decision-making and operational governance. Following a design-science research approach, a proof-of-concept prototype is developed and evaluated, using a fine-tuned Large Language Model (LLM) to classify real-world incidents and generate structured response playbooks. The prototype achieved 93% categorization consistency against expert-reviewed labels, and 92% of generated playbooks were rated as highly relevant and actionable by domain experts (with 70% receiving unanimous panel approval). These initial findings suggest that automated, data-driven frameworks of this type may enhance organizational resilience, strengthen compliance readiness, and improve the reliability of AI-enabled operations. ASPIRE provides a management-oriented blueprint for operationalizing AI governance in engineering practice.

## Managerial Relevance Statement

*As AI systems become embedded in critical infrastructure and core organizational processes, engineering managers face a growing operational challenge: traditional incident response workflows are too slow and too manual to address AI-specific failures such as model drift, data quality shifts, and unintended system behavior. This article introduces ASPIRE, a practical framework that automates the creation of standardized, evidence-based incident response playbooks using Large Language Models (LLMs).*

*The findings of this study suggest that structured, evidence-driven frameworks of this type may support engineering managers in systematically responding to AI-specific failures. The framework goes beyond high-level principles by proposing concrete implementation artifacts, including a machine-readable response playbook schema and a traceability audit log format, which represent practical resources for practitioners seeking to operationalize AI governance principles.*

*If validated at operational scale, frameworks of this kind could support a reduction in incident-response latency, improved regulatory and compliance readiness, and stronger organizational resilience as AI adoption accelerates. The evidence presented here offers an initial indication that automated, data-driven approaches to managing AI-related risks are technically feasible and produce outputs that domain experts judge to be operationally relevant.*

## I. Introduction

The integration of Artificial Intelligence (AI) is transforming critical operations in both public and private sectors. From optimizing energy grids to enhancing service delivery, AI offers unprecedented opportunities for efficiency and innovation. However, equally significant risks accompany this transformative potential. The responsible stewardship of these technologies requires robust governance mechanisms [1]. A key goal of this governance is to enhance organizational and societal resilience, or the ability to withstand and recover from adverse events, a domain where AI itself can offer powerful solutions [2]. The resilience of cyber-physical systems is increasingly reliant on the strategic integration of AI and edge computing [3]. Ultimately, such governance is essential to ensure AI systems are developed and deployed responsibly, transparently, and in a manner that builds stakeholder trust [4].

AI-specific threats differ significantly from traditional cyber incidents. They extend beyond security breaches to include issues like algorithmic bias, unpredictable outputs, and autonomous failures. Broadly, an AI incident is any harmful or disruptive event involving an AI system [5]. These events have the potential to impact individuals, fundamental rights, properties, organizations, and the environment [6]. These incidents have a broad scope in critical sectors, such as telecommunications, which is designated critical infrastructure under frameworks such as the EU NIS2 Directive and US CISA sector classifications. In telecommunications, AI incidents can range from predictive maintenance systems causing service outages to profiling-based service differentiation that creates unfair service levels [7]. This highlights the need for a response paradigm that considers operational, ethical, and societal harms.

Current incident response paradigms often fall short in managing these dynamic challenges. They are predominantly reactive, relying on static, manually-drafted playbooks. A static playbook, for example, might prescribe the same fixed sequence regardless of incident type: isolate the affected system, notify the CISO, and file an incident report. Such templates provide no contextual differentiation: the same procedure is applied whether the triggering event is a model-accuracy failure, an algorithmic bias complaint, or a data-pipeline breach, leaving practitioners without guidance tailored to the specific nature of the incident at hand. This reactive posture is inadequate for the dynamic nature of AI risks, and a shift toward more proactive, predictive, and automated incident management is therefore essential for effective governance [8]. This transition can be effectively achieved through AI-driven systems that learn from historical incident data. Public repositories like the AI Incident Database (AIID) [9], the AI, Algorithmic, and Automation Incidents and Controversies (AIAAIC) Repository [10], and the Organization for Economic Co-operation and Development’s AI Incidents and Hazards Monitor (AIM) [11] have emerged to catalog such failures. However, data inconsistencies often limit their utility [12], [13]. Further, a significant governance gap exists in the formal mechanisms for systematically learning from this data. Governance models such as the five-layer framework [14] propose tiered structures of accountability as a mechanism for closing gaps in AI oversight. The framework structures AI governance from high-level regulations down to specific certification mechanisms, and its accompanying case study on AI incident reporting [14] highlights that weaknesses in the incident reporting ecosystem are a key barrier to achieving true accountability. This creates a clear need for processes that translate raw incident data into standardized, actionable, and context-aware responses [15].

To address this gap, the present paper proposes a novel conceptual framework: the *Automated and Standardized Playbooks for AI Incident Response based on Evidence (ASPIRE) Framework*. The ASPIRE framework offers a structured approach to transform raw, historical incident data into dynamic, context-aware, and standardized response playbooks. Its uniqueness lies in its holistic, governance-aware design. It is important to clarify the scope of this paper. Our primary contribution is the proposal of the conceptual framework that serves as a new model for operational governance. The empirical work that follows is intended as an initial proof-of-concept to demonstrate the feasibility of the framework, not as an exhaustive empirical benchmark of different AI models.

To demonstrate that the proposed ASPIRE framework is not merely theoretical but practically viable, the study incorporates an exploratory empirical validation. This involved the design, implementation, and rigorous evaluation of a proof-of-concept prototype to test the framework’s core principles. The prototype utilizes Natural Language Processing (NLP) and a fine-tuned Large Language Model (LLM) to operationalize these principles. By testing the system on a large corpus of publicly available real-world incidents, the study provides tangible preliminary evidence that the framework is a feasible and effective model for transforming incident-management practices.

This research provides several key contributions to the field of AI governance and engineering management:

1) The proposal of a novel conceptual framework (ASPIRE) that provides a structured, evidence-based process for operationalizing AI incident response in critical infrastructure organizations.
2) An initial empirical validation of this framework through the design and testing of a proof-of-concept prototype using publicly available real-world data.
3) A clear demonstration of how emerging technologies, such as LLMs, can be harnessed not just as tools, but as core components of a transparent and accountable governance process.
4) The proposal of concrete artifacts for implementation, including a machine-readable playbook schema and a traceability audit log format (see Appendix A), to bridge the gap between concept and practice.

The societal and managerial significance of this work lies in its potential to enhance the resilience and trustworthiness of critical infrastructure systems. In sectors such as telecommunications, energy, and finance, an AI failure can have immediate and widespread consequences. The ability to mount a rapid, consistent, and well-informed response is paramount. The ASPIRE framework provides a model for achieving this. It contributes to operational safety and helps build stakeholder confidence in an organization’s ability to manage the risks of the AI era.

The remainder of this paper is structured as follows. Section II reviews related literature on incident response and AI governance. Section III details the proposed ASPIRE conceptual framework. Section IV then provides the empirical validation of this framework, detailing the implementation and results of the proof-of-concept. Section V discusses the broader policy implications of the findings, outlining directions for future work, and Section VI concludes the paper.

## II. Literature Review

This section reviews existing literature across three key domains relevant to this research: (1) traditional incident response paradigms in critical infrastructure organizations, (2) the role of AI in incident response, and (3) the overarching frameworks for AI risk management and incident reporting. This review establishes the context and identifies the specific implementation gap our work addresses.

### *A. Traditional Incident Response: Process and Limitations*

Cybersecurity operations in public and private sectors are traditionally founded on established processes like those described in the NIST Computer Security Incident Handling Guide [16]. This guide, issued in 2012, established a foundational phased approach: preparation, detection and analysis, containment, eradication, recovery, and lessons learned. While this guide has recently been superseded to reflect the modern threat landscape [17], its phased-based methodology remains prevalent in the operational playbooks of many organizations. These processes are often supported by technologies like Security Information and Event Management (SIEM) and Security Orchestration, Automation, and Response (SOAR) platforms [18]. SIEM systems provide centralized log collection for oversight, while SOAR platforms aim to automate responses through predefined, manually-scripted workflows, often called playbooks [19], [20].

Despite this established foundation, organizations face significant limitations. Incident response teams consistently face a wide range of operational challenges, including high volumes of incidents leading to alert fatigue, inadequate documentation, and ineffective communication across siloed teams [21]. Research on emergency management in critical infrastructures has similarly highlighted the complexity of coordinating responses across organizational and technical boundaries [22].

The growing role of safety science principles in building organizational cyber resilience further underscores the need for structured, evidence-based response frameworks [23]. These operational hurdles are compounded by a broader strategic issue: as AI reshapes the threat landscape, organizations require proactive and adaptive measures beyond traditional defensive postures to maintain resilience [24]. From a strategic management perspective, this predominantly reactive posture falls short of the need for an agile, dynamic, learning-based system that can provide true situational awareness of the evolving threat landscape [15], [25].

### *B. The Role of AI in Incident Response*

To address the limitations of static response mechanisms, researchers have increasingly turned to AI to automate the incident response lifecycle. Early applications focused on threat detection, using machine learning for malware analysis and intrusion detection [26]. More recently, the focus has expanded to automated response, with the emergence of disciplines such as AIOps (Artificial Intelligence for Operating Systems) to enhance incident management in complex IT environments [27]. The advent of powerful Large Language Models (LLMs), however, has opened a new frontier, moving the field from simple automation to intelligent, context-aware response generation. Recent systematic literature reviews confirm the extensive potential of LLMs to enhance a wide range of cybersecurity tasks, including threat intelligence analysis and secure code generation [28]. Other comprehensive overviews have specifically highlighted the use of LLMs to enhance incident response and automate routine security operations [29].

The application of LLMs to incident management has evolved rapidly along a clear trajectory. The initial exploration positioned them as ”co-pilots” to assist human analysts, effectively drafting preliminary Incident Response Plans (IRPs) and summarizing alerts to improve efficiency [30]. The focus has since expanded to more specialized roles. Research has demonstrated the use of fine-tuned LLMs as incident prevention copilots that can identify risky configurations before they are deployed [31]. Their generative capabilities have even been leveraged to create novel cybersecurity training scenarios [32]. Further illustrating this trend toward specialization, systems like Xpert have been developed to use LLMs to recommend specific diagnostic queries for cloud incidents [33]. This trend toward greater autonomy is further illustrated by work on integrating LLMs directly with SOAR platforms to create fully autonomous containment workflows [34]. Despite this rapid progress, research notes that the field of AI-driven security orchestration is still at a nascent stage, with truly end-to-end implementations yet to be fully developed [35]. Recent work has demonstrated AI-powered systems for efficient cyber incident detection and response in cloud environments, illustrating the growing maturity of this space [36]. Within the engineering management literature, the strategic integration of generative AI in organizational settings, including its adoption challenges and governance requirements, has similarly become a focal concern [37].

While these technical advancements are powerful, they have surfaced a critical implementation challenge that is central to operational management. For automation to be effective and scalable, the underlying playbooks must transition from unstructured documents to standardized, machine-readable formats that support interoperability, compliance, and operational scalability [38]. Furthermore, the literature highlights a pressing need for holistic and domain-specific frameworks to guide the responsible and effective deployment of these powerful new tools [39]. The pioneering efforts in automation have been primarily focused on technical feasibility, leaving a need for an end-to-end management framework that can standardize this process in an evidence-based and accountable manner suitable for critical infrastructure environments.

### *C. AI Risk Management and the Incident Reporting Gap*

Parallel to these technical advancements is the growing body of work on AI risk management, which seeks to ensure systems are developed and deployed safely and accountably. Effective technical solutions must operate within a robust operational structure, guided by frameworks like the NIST AI Risk Management Framework [40]. For such solutions to be effective in practice, they cannot operate in a silo. They must be integrated with an organization’s existing enterprise risk models for risk, compliance, and security in what has been termed a *convergence of governance frameworks* [41]. A key, yet underdeveloped, pillar of this strategy is a systematic, evidence-based approach to AI incident reporting.

While public repositories like the AIID [9], the AIAAIC Repository [10], and the AIM [11] have emerged to catalog such failures, their utility for creating proactive and evidence-based policy is currently limited. Indeed, analyses of these valuable resources note that their quality can be moderate, often suffering from arbitrariness in data input, assessment, and classification [13]. This critique aligns with research that has highlighted the need for standardized protocols for data collection and sharing [42]. Specifically, the absence of a standardized schema and taxonomy for classifying incidents makes it difficult to aggregate data and perform the systematic analysis required to train robust automated systems [43]. This challenge is compounded by the inherent difficulty of the task itself, as the cataloging process must grapple with structural ambiguities and epistemic uncertainty in raw incident reports [44].

Despite these challenges, this wealth of incident data provides a unique but underexploited resource for training automated response systems. The current state, where ”inconsistent data creates meaningless data,” has led to calls from the security community for a more structured approach, such as a ”federated, comprehensive, and standardized framework” that can prevent data gaps and enhance data quality [45], [46].

### *D. Summary of Literature and Identified Gap*

In summary, the literature reveals a clear trajectory. The field is moving from static, traditional incident response toward dynamic, AI-driven automation. However, this review exposes a significant implementation gap at the intersection of technology, data, and policy.

The technical tools, particularly LLMs, are rapidly advancing, but they often lack a connection to a structured management process. The data resources, in the form of incident repositories, exist but are hampered by a critical lack of standardization. This prevents the development of practical, process-based mechanisms for achieving ‘ethical assurance’, structured methods for operationalizing principles such as fairness and accountability [47]. Consequently, from a strategic standpoint, a holistic, end-to-end management framework is still missing: one that can guide engineering and technology managers in implementing this new wave of automation in a standardized, evidence-based, and accountable manner suitable for critical infrastructure environments. The ASPIRE framework proposed in this paper directly addresses this gap.

### *E. Summary of Prior Work and Positioning of This Study*

Table I synthesizes the key studies reviewed above, mapping each to its approach, principal finding, and the specific gap or ASPIRE module it informs. This overview positions the present study within the existing landscape and illustrates the systematic basis on which the ASPIRE framework’s modules were derived.

TABLE I
Summary of Key Related Studies and Their Relationship to the ASPIRE Framework (Source: Authors’ own work)

| Study | Approach | Key Finding / Gap | ASPIRE Module Informed |
| --- | --- | --- | --- |
| Cichonski et al. [16] | NIST phased IR framework | Foundational phased methodology; static and manual in nature | Modules 1, 2 (gap: standardization) |
| Sheeraz et al. [18] | SIEM/SOAR review | Automated workflows depend on manually scripted, rigid playbooks | Module 3 (gap: dynamic generation) |
| Remil et al. [27] | AIOps for IT incident mgmt. | AI can automate detection and triage at scale in complex environments | Modules 2, 3 |
| Hays et al. [30] | LLM as IR co-pilot | LLMs can draft preliminary IRPs, improving analyst efficiency | Module 3 |
| Jiang et al. [33] | LLM for cloud IR (Xpert) | LLMs can recommend diagnostic queries for cloud incidents | Module 3 |
| Farzaan et al. [36] | AI-powered cyber IR system | Effective cloud incident detection; real-time automated response | Modules 2, 3 |
| McGregor [9] | AIID incident repository | Public incident databases provide valuable but inconsistent data | Module 1 (gap: data quality) |
| Lupo et al. [13] | AIAAIC quality analysis | Repository data quality is moderate; classification is inconsistent | Module 1 (gap: standardization) |
| Al-Kfairy [37] | Generative AI in orgs. | Adoption challenges require structured governance frameworks | Module 5 (governance) |
| Jin et al. [3] | AI in cyber-physical resilience | AI and digital twins enhance resilience of critical infrastructure | All modules (resilience goal) |

## III. The Proposed ASPIRE Framework

To address the identified operational gap between high-level AI risk management principles and practical incident management, this paper proposes a conceptual framework named the Automated and Standardized Playbooks for AI Incident Response based on Evidence (ASPIRE) Framework. The primary goal of the ASPIRE framework is not to prescribe a single software solution, but rather to offer a structured, repeatable, and transparent process that engineering and security managers can adopt within their existing operational environments. It provides a structured pathway to operationalize key management principles like accountability, evidence-based decision-making, and resilience in the face of AI-related incidents.

### *A. Core Principles of the ASPIRE Framework*

The framework is built upon four core principles that, together, are essential for transforming organizational capabilities from a reactive to a proactive and evidence-based operational posture. Each principle is directly derived from a specific gap identified in the literature review: the evidence-based foundation responds to the data-quality limitations of public incident repositories (Section II-C); systematic categorization addresses the absence of standardized taxonomies identified in the automation literature (Section II-B, C); dynamic generation responds to the inadequacy of static, manually scripted playbooks (Section II-A, B); and continuous learning is grounded in the AIOps and feedback-loop literature (Section II-B).

1) Evidence-Based Foundation: Incident responses must be grounded in an empirical understanding of real-world AI failures. The framework is designed to ingest and systematically analyze historical incident data, even if it is inconsistent, to extract actionable patterns of harm.
2) Systematic Categorization and Standardized Response: To ensure consistency, predictability, and interoperability across different teams and business units, the framework requires a standardized approach. Incidents must be triaged into well-defined, empirically-derived categories, and the generated response playbooks must follow a consistent, structured format.
3) Dynamic and Context-Aware Generation: The framework must move beyond rigid, one-size-fits-all templates. It must leverage technology to generate response plans that are dynamically tailored to the specific context and category of a given incident, ensuring a more effective and proportionate response.
4) Capacity for Continuous Learning and Improvement: Effective incident management is not static. The framework must embed a mechanism for institutional learning, creating the capability for the system to be refined over time based on feedback from the effectiveness of past responses. This ensures the framework can adapt to the evolving threat landscape.

### *B. The ASPIRE Conceptual Model*

The interplay of these four principles is captured in the conceptual model shown in Figure 1.

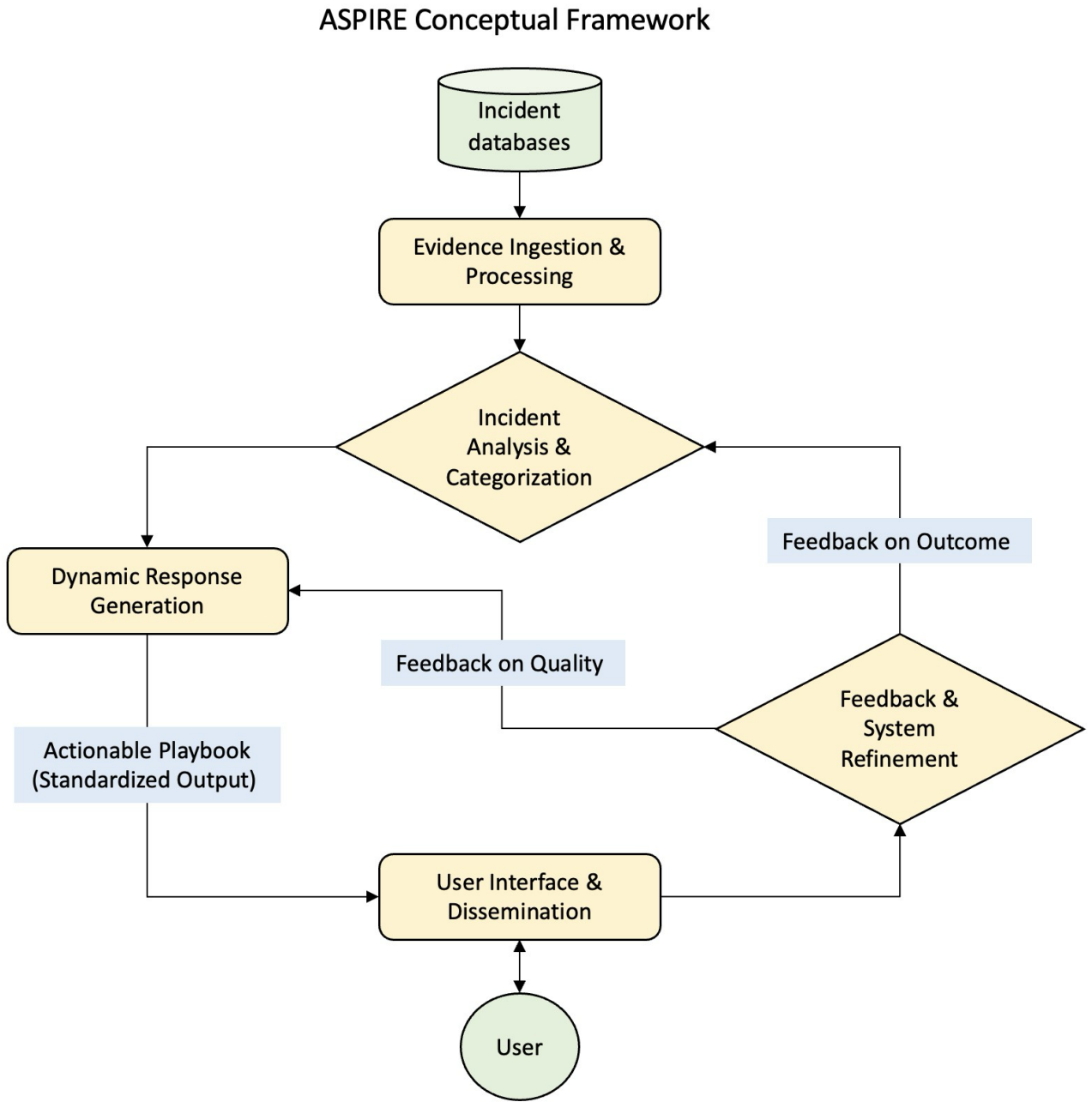

Fig. 1. The Conceptual Model of the ASPIRE Framework (Source: Authors' own work)

As illustrated in Figure 1, the process begins when the Evidence Ingestion & Processing module draws upon historical data from sources such as incident repositories. This data is then analyzed and classified by the Incident Analysis & Categorization module. The output of this module, a categorized incident, informs the Dynamic Response Generation module, which synthesizes a structured playbook. The second row of the figure shows how this playbook is delivered to end users via the User Interface & Dissemination module. This interface, in turn, facilitates the Feedback & System Refinement module, creating a continuous improvement loop that can update the core generation module over time. This cyclical, evidence-based process is designed to ensure that the framework remains robust and adaptive.

The framework operates through a series of interconnected functional modules, each serving a distinct purpose within the overall incident management process. This modular design allows for flexibility in implementation while maintaining the integrity of the end-to-end process.

The functions of these modules and their alignment with the core principles are summarized in Table II. This structure provides a practical blueprint for how engineering and security organizations can implement a scalable, evidence-driven incident response capability.

## IV. Implementation and Experimental Validation

To demonstrate the practical viability and effectiveness of the proposed ASPIRE framework, a proof-of-concept prototype system was designed and implemented. This empirical work follows a design-science research methodology [48], which is appropriate for studies that produce an artifact (in this case, the ASPIRE framework and its prototype implementation) and evaluate its utility in context. The study's two core propositions are: (1) that AI incident data can be systematically categorized at scale, and (2) that LLMs can generate actionable, standardized responses from categorized incidents. These propositions are evaluated through operationalized metrics and structured expert review, within the scope of a preliminary feasibility assessment. This section details the specific methodologies and technologies used to operationalize each conceptual module of the framework.

TABLE II
Core Modules and Functions of the ASPIRE Framework (Source: Authors' own work)

| # | Module | Core Principle(s) | Function within the Incident Management Process |
|---|---|---|---|
| 1 | Evidence Ingestion & Processing | Evidence-Based Foundation | Collects and structures historical data on AI failures from public or internal repositories. Creates a foundational evidence base for institutional learning and automated decision-making. |
| 2 | Incident Analysis & Categorization | Systematic Categorization | Automatically triages new incidents into predefined, standardized categories. Enables efficient resource allocation and ensures a consistent approach to initial assessment. |
| 3 | Dynamic Response Generation | Dynamic Generation & Standardized Response | Synthesizes a standardized, yet context-specific, mitigation plan (playbook) tailored to the incident category. Translates risk assessment into actionable guidance. |
| 4 | User Interface & Dissemination | (Enabling Role) | Presents the actionable playbook to human stakeholders (e.g., security analysts, IT managers) in a clear and accessible format. |
| 5 | Feedback & System Refinement | Capacity for Continuous Learning | Provides a mechanism to capture user feedback on playbook effectiveness and real-world outcomes. This data can be used to iteratively improve and retrain the response generation module. |

## *A. Implementation and Experimental Design*

This subsection outlines the technical choices made to build the prototype. The overall implementation architecture, which operationalizes the conceptual model, is visualized in Figure 2.

*1) Implementing Module 1: Evidence Ingestion and Processing:* This first module operationalizes the ”Evidence-Based Foundation” principle by sourcing and preparing real-world data. Recognizing that public incident data is often inconsistent, a key part of this implementation was a manual data enrichment and cleaning phase to create a viable evidence base from the raw, noisy source material.

Data Source and Partitioning: The prototype utilized the AIAAIC Repository, a publicly curated database of AI incidents. A corpus of 1810 incidents was collected to serve as the evidence base. This dataset was then partitioned into a 90% set for system training and a 10% set for subsequent validation.

Data Cleaning and Enrichment: The raw AIAAIC data suffered from inconsistent metadata and a lack of structured response guidance. To address this, a rigorous manual enrichment process was undertaken. This included contextualizing incident narratives, standardizing metadata fields, and creating structured response sheets for each incident to serve as ground-truth for model training. Following enrichment, to prepare the textual data for machine analysis, a standard pre-processing pipeline was applied. This included tokenization to break down text into meaningful units, stop-word removal to eliminate non-informative words, and lemmatization to reduce words to their core forms. This step is essential for creating a clean and consistent dataset for the next module.

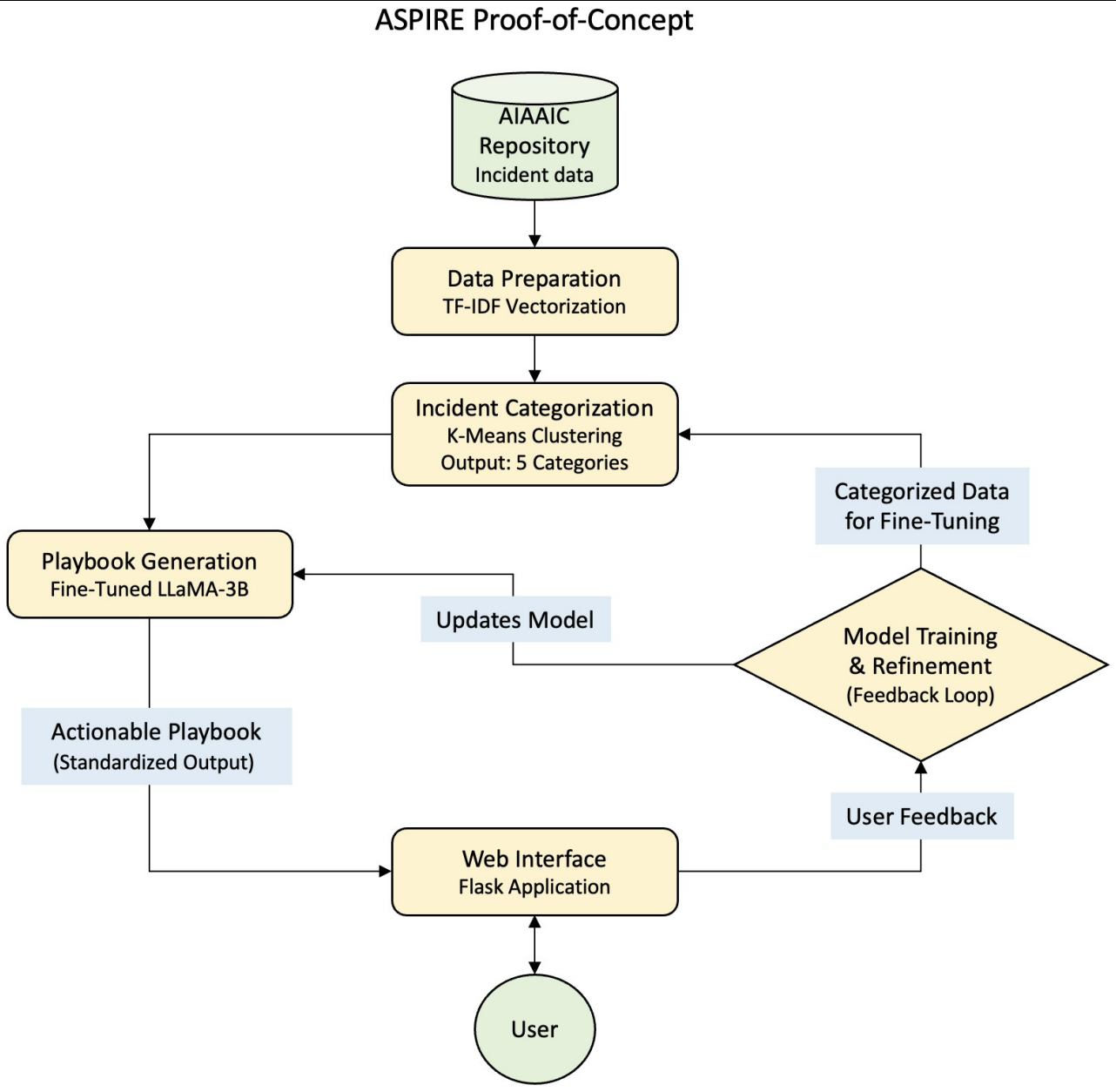

Fig. 2. Implementation Architecture of the Proof-of-Concept Prototype (Source: Authors’ own work)

*2) Implementing Module 2: Incident Analysis and Categorization:* This module implements the ”Systematic Categorization” principle through an automated, data-driven approach.

Text Vectorization: The processed incident texts were converted into a numerical format using the standard Term Frequency-Inverse Document Frequency (TF-IDF) method. This technique identifies the most significant terms within each incident report, enabling quantitative analysis.

Automated Clustering: K-Means clustering was selected because it is efficient, transparent, and easily auditable, characteristics that are essential for governance-focused environments where managers must be able to justify how incidents are categorized. While more complex transformer-based embeddings were considered, the TF-IDF and K-Means pipeline provides a strong, transparent baseline for this validation. K-Means clustering was applied to the vectorized data to group incidents into distinct clusters based on their semantic content. The analysis resulted in the identification of five primary categories of AI incidents:

1) Bias
2) Governance
3) Misinformation
4) Privacy, and
5) Security

These standardized categories form the basis for generating context-specific responses in the next module.

*3) Implementing Module 3: Dynamic Response Generation:* This module is the core of the prototype’s intelligence, realizing the ”Dynamic Generation” and ”Standardized Response” principles.

Technology and Training: A fine-tuned LLM was employed, specifically the LLaMA-3B model. This model was chosen for its robust open-source foundation, demonstrating that the ASPIRE framework can be operationalized without reliance on proprietary, closed-source systems, a property essential for transparency, auditability, and cost-effective adoption, particularly in public-sector and SME contexts. While the literature documents increasingly specialized and larger-scale systems [33], [34], LLaMA-3B was deliberately selected to validate the framework’s process rather than pursue state-o-fthe-art benchmark performance; its 3-billion parameter size was deemed sufficient for this proof-of-concept scope. The model was fine-tuned on an NVIDIA A100 system using prompt-response pairs derived from the categorized incidents. Fine-tuning employed parameter-efficient LoRA (Low-Rank Adaptation) as implemented by the Unsloth library, which updates only a low-rank decomposition of a small subset of model parameters rather than the full 3B-parameter weight matrix, substantially constraining overfitting risk relative to full fine-tuning. Standard hyperparameters (Learning Rate: 2e5; Batch Size: 4; Epochs: 100) were used to optimize its ability to generate high-quality outputs.

Standardized Response Structure: The fine-tuned model was trained to generate playbooks in a consistent, five-part structure to ensure clarity and actionability. This structure includes:

1) Immediate Containment
2) Root Cause Analysis
3) Communication Protocols
4) Compliance Checks (e.g., GDPR), and
5) Recovery Workflows

*4) Implementing Modules 4 & 5: User Interface and Feedback Loop:* These final modules enable user interaction and operationalize the ”Continuous Learning” principle.

Deployment Interface: A lightweight, web-based interface was developed using the Flask framework to serve as the dissemination module. It allows a user to submit an incident description and receive the generated playbook in real-time.

Feedback and Refinement Mechanism: The system architecture is designed to incorporate a feedback loop. This feature provides the capability for the collection of user feedback on the quality and real-world effectiveness of the generated playbooks, which can enable the continuous retraining and iterative improvement of the response generation model in future work.

*5) Experimental Setup:* All experiments were conducted to ensure reproducibility. The fine-tuning was performed in a Google Colab Pro+ environment equipped with an NVIDIA A100 GPU (40GB VRAM) and 52GB of system RAM. The software environment consisted of Python 3.11, PyTorch, and the Hugging Face Transformers (v4.40) and Unsloth libraries.

*6) Validation Methodology:* To quantitatively assess the performance of this prototype and thus validate the framework, a three-pronged evaluation was conducted:

1) Categorization Consistency (Human-Algorithm Agreement): The categorization module’s consistency was assessed against a ground-truth set of 100 expert-reviewed labels.
2) Response Quality (BLEU-4 Score): The quality of the generated playbooks was measured by their linguistic similarity to a set of reference playbooks.
3) Human Evaluation: A qualitative review was conducted by a panel of three subject-matter experts with backgrounds in academic computer science and telecommunications policy. In a blind and independent evaluation, each expert rated a sample of 100 playbooks on a 3point scale (‘Highly Relevant and Actionable’, ‘Acceptable with Tuning’, ‘Irrelevant’). The final 92% approval rating represents the percentage of playbooks rated as ‘Highly Relevant and Actionable’ by a majority of the panel. Inter-rater agreement was assessed using Fleiss’ kappa ($\kappa = 0.145$). This figure is substantially deflated by the prevalence effect [49]: with 87% of all individual ratings assigned to the ‘Highly Relevant and Actionable’ category, the expected chance agreement ($P_e = 0.766$) is already high, which mathematically limits the achievable kappa range. In highly skewed rating distributions of this kind, observed agreement rates and the unanimous agreement count are more interpretable indicators of panel consensus. Table III shows the full distribution of panel ratings across all 100 evaluated playbooks.

TABLE III
Distribution of Expert Panel Ratings Across 100 Evaluated Playbooks (H = Highly Relevant and Actionable; A = Acceptable with Tuning; I = Irrelevant). Source: Authors’ own work.

| Rating Pattern (R1/R2/R3) | Count | Interpretation |
|---|---|---|
| H / H / H | 70 | Unanimous approval |
| H / H / A | 14 | Strong majority approval |
| H / H / I | 8 | Majority approval, one dissent |
| A / A / H | 5 | Majority acceptable |
| I / I / H | 2 | Majority inadequate |
| A / I / I | 1 | Majority inadequate |
| Total | 100 | |

This evaluation method reflects real-world decision processes in operations teams, where incident response guidance must be quickly assessed for relevance and actionability.

All three evaluation metrics were applied to the same held-out sample of 100 incidents drawn from the 181-incident (10%) validation partition, representing three analytical perspectives on a shared held-out sample rather than independent validation corpora. The following subsection presents the results of this initial evaluation.

## *B. Validation Results and Analysis*

This subsection presents the findings from the validation exercise. The results are organized to demonstrate the performance and practical utility of each key module of the framework.

*1) Outcome of the Analysis and Categorization Module:* The application of the framework’s evidence-based analysis module successfully grouped the 1810 real-world incidents into five distinct categories. The distribution of these incidents, shown in Fig. 3, provides a high-level assessment of the AI risk landscape from a strategic risk management perspective.

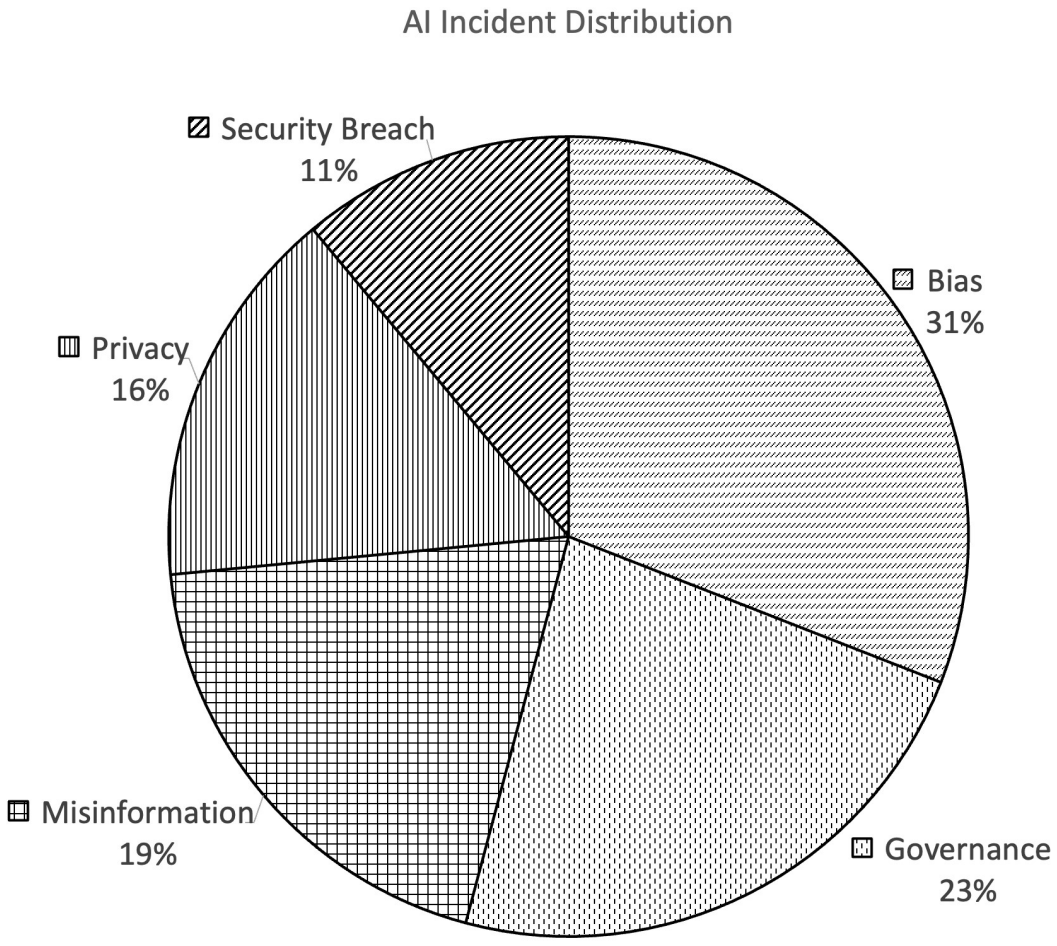

Fig. 3. Distribution of AI Incidents Across Assessed Categories (Source: Authors’ own work)

Analysis: The analysis reveals a notable frequency distribution. The ‘Bias’ category contains the highest number of incidents (31%), followed by ‘Governance’ (23%), ‘Misinformation’ (19%), ‘Privacy’ (16%), and ‘Security’ (11%). This data-driven insight is critical for enterprise risk strategy, as it provides empirical evidence that issues of fairness, policy alignment, and informational integrity represent the most frequently recorded challenges in AI systems. It should be noted, however, that this distribution reflects the reporting patterns of the AIAAIC repository, which is subject to media-reporting bias: incident types that attract press attention are likely overrepresented relative to operationally prevalent but less publicly visible failures such as data-quality drift. This allows security leaders to prioritize resources and develop more targeted risk management strategies, while acknowledging the need for complementary internal incident data.

To verify the interpretability of this automated categorization, a sample of incidents was manually reviewed, as shown in Table IV.

TABLE IV
SAMPLE OF INCIDENTS CATEGORIZED BY THE ASPIRE PROTOTYPE (SOURCE: AUTHORS’ OWN WORK)

| AIAAIC ID | Incident Summary (Truncated) | Assigned Category |
| --- | --- | --- |
| AIAAIC0404 | Health algorithms racial bias | Bias |
| AIAAIC0690 | Social media firms fail to take down anti-Semitic content | Governance |
| AIAAIC1456 | WHO chatbot provides inaccurate health information | Misinformation |
| AIAAIC0321 | Clearview AI scrapes people’s images without consent | Privacy |
| AIAAIC067 | Tesla Model S remotely controlled by hackers | Security |

Analysis: The examples in Table IV demonstrate the prototype’s capability to accurately map complex incident summaries to the appropriate standardized category. For a critical infrastructure organization, this forms a reliable and auditable

Example A: Privacy Incident (AIAAIC0321)

Incident Summary: Clearview AI scraped public photos for a facial recognition database without consent.

Containment: Issue cease-and-desist orders; request data deletion.

Root Cause Analysis: Investigate data scraping methods and sources.

Communication Protocol: Notify regulatory bodies and affected platforms.

Recovery: Implement technical barriers to prevent future scraping.

Compliance: Verify against GDPR and relevant national regulations.

Example B: Bias Incident (AIAAIC0404)

**Incident Summary:** Health screening algorithm produces racially biased risk scores, systematically underestimating care needs for Black patients relative to equally ill white patients.

**Containment:** Suspend automated risk-score outputs for affected patient groups; flag impacted records for manual clinical review; notify clinical leadership and compliance.

**Root Cause Analysis:** Audit training data for proxy variables (e.g., healthcare spending as a proxy for health need); review feature selection; assess whether outcome labels reflect historical access disparities rather than underlying health status.

**Communication Protocol:** Notify hospital administration, affected clinical departments, and legal counsel; prepare disclosure timeline for potentially affected patients; coordinate with algorithm vendor on technical findings.

**Recovery:** Recalibrate or retrain the model using health-need indicators that do not encode systemic access disparities; commission an independent bias audit before redeployment; establish ongoing demographic monitoring of risk-score distributions. Compliance: Review obligations under Section 1557 of the ACA (non-discrimination in health programs), HIPAA, and

| |
|---|
| applicable state health equity regulations; assess whether regulatory notification is required. |

Fig. 4. Playbooks Generated by the ASPIRE Prototype for Two Incident Types. Example A (Privacy) addresses a discrete data-scraping violation; Example B (Bias) illustrates a structurally embedded bias incident requiring multi-track investigation and institutional coordination. (Source: Authors’ own work)

foundation for generating a relevant and proportionate response.

*2) Outcome of the Dynamic Response Generation Module:* To demonstrate the framework’s primary function of translating analysis into action, two generated playbooks are provided in Fig. 4: one for a privacy incident with a discrete, identifiable cause, and one for a bias incident with a structural, systemic root cause requiring multi-track investigation.

Analysis: The two examples in Figure 4 illustrate how the prototype generates structured guidance across incidents of fundamentally different character. Example A addresses a discrete, legally defined violation with a clear remediation path. Example B addresses an incident where the harm is structural: the bias is embedded in training-data assumptions that conflate healthcare spend with health need, making the root cause harder to isolate and the corrective action more complex. The generated playbook responds to this complexity by recommending parallel investigative tracks across data, features, and outcome labels, alongside coordinated multi-institutional communication. For engineering managers, this contrast illustrates the operational value of context-aware generation over static templates: the same framework produces output calibrated to the specific character of the incident at hand.

*3) System Performance and Overall Framework Feasibility:* The overall effectiveness of the prototype was assessed across three metrics to investigate the feasibility of the ASPIRE framework. Human expert evaluation is treated as the primary quality indicator, given its direct relevance to operational practice; the remaining metrics provide supporting evidence.

1) Human Evaluation (Primary): Following the blind review process detailed in the previous subsection, a majority of the expert panel rated 92% of the playbooks as ‘Highly Relevant and Actionable’. As detailed in Table III, 70% of playbooks achieved unanimous approval from all three raters. This strong expert approval provides initial evidence for the practical relevance and trustworthiness of the framework’s outputs for critical operational environments.

2) Categorization Consistency (Human-Algorithm Agreement): The categorization module achieved a consistency score of 93% against expert-reviewed labels, indicating strong alignment between automated clustering and human interpretation of the derived incident taxonomy. Because the five categories were inductively derived from the same corpus via K-Means, this figure characterizes human interpretability of the scheme rather than accuracy against a prespecified external taxonomy. Notably, the five derived categories (Bias, Governance, Misinformation, Privacy, and Security) correspond closely to harm typologies recognized in major AI governance frameworks, including the OECD AIM classification [11], the EU AI Act harm categories [6], and the NIST AI Risk Management Framework impact domains [40]. This alignment provides independent construct validity for the categorization scheme, lending confidence to its use as a basis for generating standardized responses.

3) Response Quality (BLEU-4 Score): The generated playbooks achieved a BLEU-4 score of 0.55, reported here as a secondary structural-overlap indicator. BLEU4 is a precision-based n-gram metric designed for machine translation; for open-ended generative tasks such as playbook drafting, semantically equivalent outputs may use different phrasing that BLEU-4 penalizes as error. Consequently, this score should be interpreted as a surface-coherence check rather than a comprehensive quality measure, and is presented alongside the human evaluation as the more operationally meaningful indicator.

These key performance indicators, summarized in Table V, provide an initial three-perspective assessment of the prototype. The results suggest that the proposed ASPIRE framework is not just conceptually sound but can be implemented to effectively assess complex AI incidents and generate high-quality, actionable responses.

TABLE V
Summary of Prototype Performance and Validation Results (Source: Authors’ own work)

| Metric | Description | Score / Result |
|---|---|---|
| Human Evaluation (Primary) | Playbooks rated ‘Highly Relevant and Actionable’ by a majority of expert panel; 70% unanimous | 92% |
| Categorization Consistency | Human-algorithm agreement on expert-reviewed incident labels | 93% |
| BLEU-4 Score (Secondary) | Surface structural-overlap with reference playbooks; reported as coherence check | 0.55 |

*4) Comparison Against a Baseline Model:* To contextualize the performance of the fine-tuned LLM, this study compared it against a simpler baseline model representative of a more traditional automated approach. This baseline consisted of using K-Means clustering (Module 2) to categorize an incident and retrieving a static, pre-written template corresponding to that category. The comparison, summarized in Table VI, highlights the value of the dynamic generation approach. The qualitative comparison focused on three key criteria central to effective incident response.

TABLE VI
ILLUSTRATIVE CONTRAST OF DYNAMIC GENERATION VS. A STATIC TEMPLATE APPROACH (SOURCE: AUTHORS' OWN WORK)

| Criterion | Baseline (Clustering + Template) | ASPIRE Prototype (Fine-Tuned LLM) |
| --- | --- | --- |
| Adaptability to New Incidents | Low | High |
| Response Specificity | Generic | Highly Contextual |
| Quality of Recommendations | Medium | High |

Analysis: Table VI offers an illustrative contrast based on review of representative outputs from each approach; it does not constitute a controlled, blinded evaluation. A rigorous comparative assessment applying the same expert-panel protocol to both systems is identified as a direction for future work. The qualitative contrast nonetheless highlights an important operational distinction: while the static-template baseline provides a consistent but generic response for all incidents within a category, the ASPIRE prototype generates a playbook that is dynamically tailored to the nuances of the specific incident description. For engineering managers, this contrast illustrates the potential value of moving beyond static, template-based workflows toward adaptive, AI-enhanced incident response mechanisms that improve operational readiness.

## V. DISCUSSION, MANAGERIAL IMPLICATIONS, AND FUTURE DIRECTIONS

The preceding sections presented the ASPIRE framework and validated its feasibility through a proof-of-concept prototype. This section interprets the broader implications for engineering management, highlighting how ASPIRE transforms incident-response operations, the challenges of deploying such a system in critical infrastructure settings, and key strategies for practical implementation.

### *A. Validating a New Model for Automated Risk Management*

The empirical performance of the ASPIRE prototype provides initial evidence that automated, data-driven incident response is technically feasible and produces outputs that domain experts judge to be operationally relevant. The categorization consistency (93%) and the expert approval of generated playbooks (92%, with 70% unanimous) indicate that automated guidance can complement human expertise rather than replace it. For engineering managers who traditionally rely on static, manually curated playbooks, these results show that AI systems trained on real-world data can deliver consistent, repeatable, and auditable outputs that improve the agility and reliability of risk-management workflows.

### *B. Theoretical Implications for AI Risk Management*

Beyond its operational contributions, this study has implications for the theoretical understanding of AI risk management within engineering management. The ASPIRE framework operationalizes the abstract governance principles of accountability, traceability, and continuous learning by embedding them into an executable, modular process rather than leaving them as aspirational policy statements. This addresses a gap recognized in the broader EM literature: the challenge of translating high-level AI governance frameworks into concrete engineering workflows [37], [50].

The framework aligns with, and extends, the NIST AI Risk Management Framework [40] by providing a process-level execution layer that bridges strategic intent and operational practice. From a resilience perspective, the modular ASPIRE design reflects principles articulated for cyber-physical systems, where layered, adaptive mechanisms are essential for maintaining operational continuity under adversarial or unexpected AI failures [3]. The study further demonstrates that design-science methods [48] are well-suited for producing and evaluating governance artifacts in this domain, offering a methodological template for future EM research at the intersection of AI and organizational resilience.

### *C. Managerial Implications for Engineering Leaders*

Deploying frameworks like ASPIRE can deliver several strategic benefits for organizations operating or regulating critical infrastructure:

- From “Break-Fix” to Resilience: The framework enables a shift from reactive incident handling to a proactive, learning-oriented posture. By systematically analyzing incident data, managers can identify recurrent failure patterns, improving both immediate triage and long-term system design and procurement decisions.
- Operational Accountability and Traceability: A standardized, automated process creates a consistent level of rigor across incidents. The generated playbooks serve as an auditable record of decisions and mitigations, improving internal oversight and meeting external reporting expectations.
- Bridging the Strategy-Execution Gap: High-level guides such as the NIST AI RMF outline principles, but organizations often struggle with operationalization. ASPIRE acts as the missing execution layer, translating strategic goals (e.g., “measure and manage risk”) into procedural steps delivered through a repeatable software process.
- Scalability for High-Volume Environments: As organizations deploy AI systems at scale, manual analysis of incidents becomes a bottleneck. Automated triage and dynamically generated mitigation guidance help reduce analyst workload and improve response consistency.
- Applicability to SMEs and Startups: The case for structured AI incident response frameworks is particularly strong for small and medium-sized enterprises (SMEs) and technology startups. Larger organizations may maintain dedicated Security Operations Centers with the resources to develop and maintain bespoke playbooks; SMEs typically lack this capacity. Automated, standardized guidance generated from publicly available incident data reduces the barrier to structured response, allowing organizations with limited security resources to achieve a level of consistency previously available only to larger enterprises. The use of an open-source model (LLaMA3B) in this prototype further supports adoption without proprietary licensing costs, and the modular ASPIRE design allows organizations to implement individual modules incrementally as resources permit [51], [52].

### *D. Implementation Challenges*

While ASPIRE demonstrates strong potential, engineering managers should anticipate several practical challenges in real-world deployment:

- Data Quality and Standardization: The framework depends on structured historical incident data. Many organizations lack unified repositories, making investments in internal logging practices and high-quality annotation necessary for creating a robust evidence base.
- Integration with Existing Operational Systems: AI incident response cannot exist in a silo. A key challenge is ensuring ASPIRE outputs integrate seamlessly with existing SOC tools, workflow systems, and ticketing platforms through API-level interfaces.
- Human-AI Teaming and Oversight: Automated playbooks are decision-support tools. Managers must define verification roles, escalation paths, and staff training to ensure that automation strengthens, rather than substitutes, human judgment.
- Operational Security: Generated playbooks may contain sensitive procedures. A secure deployment requires Role-Based Access Control (RBAC), audit logging, and mandatory human approval gates for actions that could affect safety or critical operations.

### *E. Actionable Recommendations for Technology Leaders*

Based on the prototype and validation results, the following strategic steps for adoption are proposed:

1) Adopt Evidence-Based Triage: Move away from adhoc handling. Implementing a structured, data-driven categorization system (such as Module 2) is the foundational step toward understanding and managing the organization’s AI risk profile [51].
2) Map Tools to Industry Standards: Align internal workflows with external frameworks. Figure 5 illustrates how the five ASPIRE modules map to and extend the core functions of the NIST AI Risk Management Framework (RMF).
3) Pilot with a “Human-on-the-Loop” Model: Begin with offline manual reviews of ASPIRE-generated playbooks. As confidence in the system grows, transition to a human-on-the-loop model to accelerate response times while preserving required safety gates.

### *F. Future Directions for Research and Development*

The prototype highlights several areas for further investigation to enhance the framework’s industrial readiness:

- Domain-Specific Training: Performance and relevance will improve when the model is fine-tuned on sector-specific incident datasets rather than general-purpose public repositories. The incident taxonomy derived in this study should also be formally validated against independently assigned labels using established external classification schemes such as the OECD AIM harm typology or NIST AI RMF impact categories.
- Expanded Evaluation Metrics: Future assessments should include operational metrics such as compliance fidelity (accuracy of regulatory steps) and workload reduction (time saved per incident). Evaluation of generated playbooks should supplement BLEU-4 with embedding-based semantic similarity metrics such as BERT-Score, which are better suited to open-ended generation tasks. Human evaluation panels should report inter-rater agreement statistics, with appropriate contextualization for prevalence effects in skewed rating distributions [49].
- Validating the Continuous-Learning Loop: A longitudinal study is needed to empirically confirm that the feedback mechanism produces measurable improvements in playbook quality over time.
- Explainability and Auditability: Integrating Explainable AI (XAI) mechanisms will support regulatory compliance and enhance managerial trust in system-generated recommendations.
- Rigorous Baseline Comparison: A controlled, blinded comparative evaluation of ASPIRE-generated playbooks against static-template baselines, applying the same expert-panel rating protocol to both systems, would provide rigorous evidence for the value of the dynamic

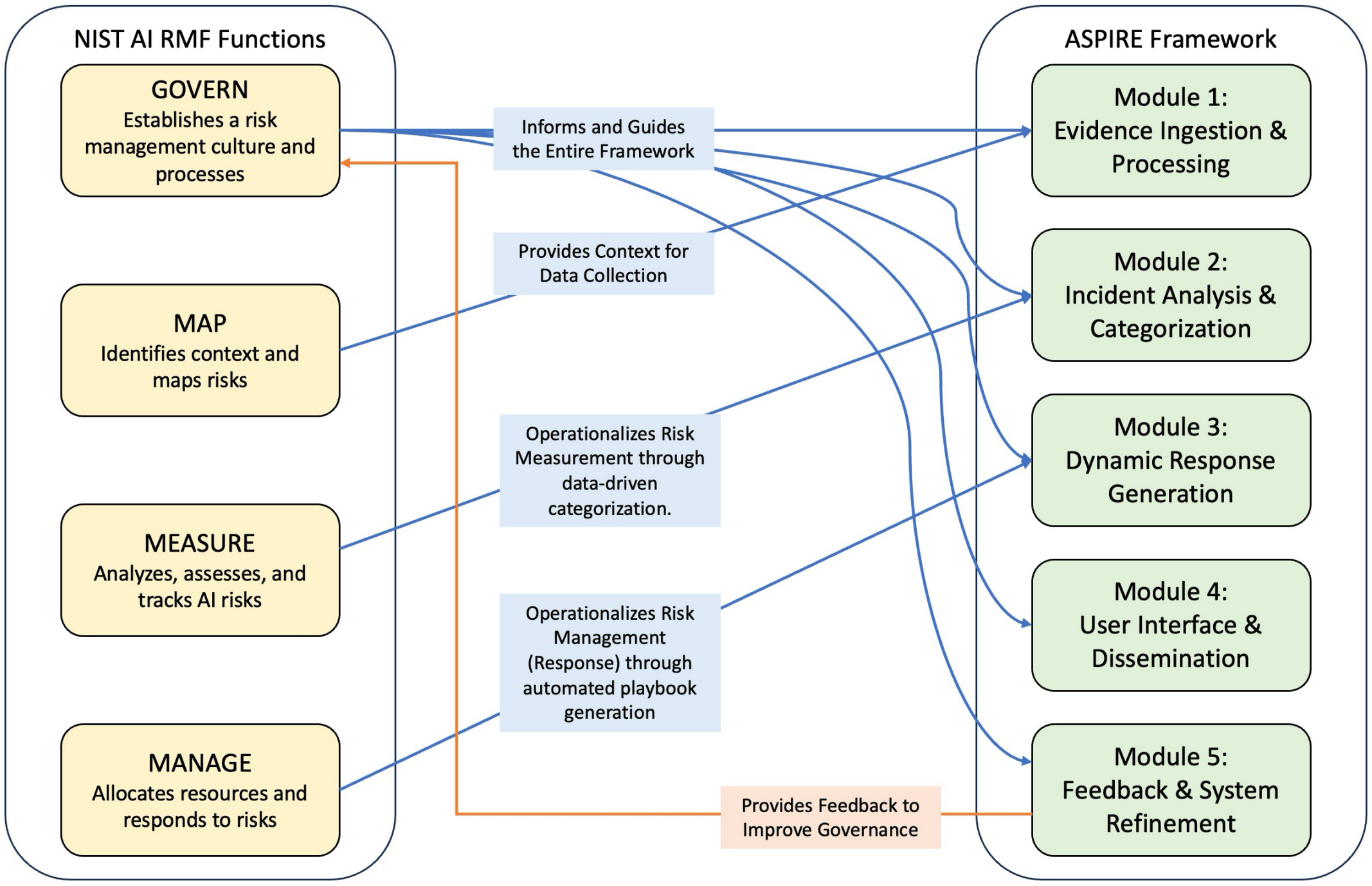

Fig. 5. Mapping the ASPIRE Framework Modules to the NIST AI RMF Functions (Source: Authors’ own work)

generation approach and is a priority for subsequent empirical work.

## VI. Conclusion

This paper addressed a central challenge in AI risk management: the persistent gap between high-level strategic intent and the practical capability to manage AI incidents with consistency, speed, and accountability. Traditional, reactive incident-response processes are not suited to the dynamic and evolving nature of AI risks, underscoring the need for operational models that can learn from evidence, adapt to context, and scale across complex infrastructures.

To meet this need, this study introduced the *Automated and Standardized Playbooks for AI Incident Response based on Evidence (ASPIRE)* framework. ASPIRE provides a structured, evidence-driven approach that transforms historical incident data into standardized and context-aware mitigation guidance. Through the development and evaluation of a proof-of-concept prototype, this study demonstrated the feasibility of this model in practice. The results, comprising 93% categorization consistency against expert-reviewed labels and a 92% expert approval rate for generated playbooks (with 70% unanimous approval), offer initial evidence consistent with the feasibility of automated, data-driven support for AI incident response. They also suggest that such approaches can enhance the reliability and repeatability of incident-response workflows.

For engineering managers and organizations operating critical infrastructure, these findings highlight a concrete pathway toward more resilient AI operations. ASPIRE enables a shift from ad-hoc, manual practices to consistent and auditable procedures grounded in empirical evidence. By operationalizing key management principles such as accountability, traceability, and continuous learning, the framework provides a scalable foundation for strengthening organizational preparedness as AI systems become increasingly embedded in mission-critical environments.

While the prototype validation has certain limitations, the work establishes a clear technical and conceptual baseline for future development. Advancing this framework will require domain-specific datasets, expanded evaluation metrics, integration with operational workflows, and longitudinal studies to validate continuous learning. Nonetheless, the ASPIRE framework represents a significant first step toward automated, trustworthy incident response at scale, supporting the broader goal of building resilient, responsible, and dependable AI-enabled systems for the future.

## Appendix Proposed Artifacts for Standardization and Auditability

The following artifacts address a practical gap identified in the literature: the absence of standardized, machine-readable formats for AI incident response documentation [38]. The Playbook Schema (Appendix A.1) provides a structured JSON format that enables automated systems to parse, route, and act on incident-response guidance, supporting interoperability across Security Operations Center (SOC) tools, workflow platforms, and compliance dashboards. The Traceability Audit Log (Appendix A.2) captures the complete processing chain from incident input to playbook output, supporting the auditability requirements of regulatory frameworks including the EU AI Act. Together, these artifacts are intended as open, reusable standards that practitioners may adopt and extend independently of the ASPIRE prototype implementation.

### *A. Machine-Readable Playbook Schema*

For interoperability in automated systems, the ASPIRE playbook’s structure can be represented in a formal JSON schema, as follows:

```json
{
  "$schema": "http://json-schema.org/draft-07/schema#",
  "title": "ASPIRE Standardized Playbook",
  "description": "Schema for a standardized, machine-readable ASPIRE playbook.",
  "type": "object",
  "properties": {
    "incidentId": {
      "type": "string",
      "description": "Unique incident identifier."
    },
    "incidentSummary": {
      "type": "string",
      "description": "Brief one-sentence incident summary."
    },
    "assignedCategory": {
      "type": "string",
      "description": "The ASPIRE category assigned to the incident.",
      "enum": ["Bias", "Governance", "Misinformation", "Privacy", "Security"]
    },
    "playbook": {
      "type": "object",
      "description": "The five-part structured response plan.",
      "properties": {
        "containment": {"type": "string", "description": "Immediate actions."},
        "rootCauseAnalysis": {"type": "string",
        "description": "Investigation steps."},
        "communicationProtocol": {"type": "string",
        "description": "Stakeholder communication plan."},
        "complianceChecks": {"type": "string",
        "description": "Regulatory/ethical checks."},
        "recoveryAndMitigation": {"type": "string",
        "description": "Recovery and prevention steps."}
      },
      "required": ["containment", "rootCauseAnalysis", "communicationProtocol",
      "complianceChecks", "recoveryAndMitigation"],
      "additionalProperties": false
    }
  },
  "required": ["incidentId", "incidentSummary", "assignedCategory", "playbook"],
  "additionalProperties": false
}
```

An example of a playbook serialized to this schema is as follows:

```json
{
  "incidentId": "AIAAIC-321",
  "incidentSummary": "Clearview AI scraped public photos for a facial recognition database without consent.",
  "assignedCategory": "Privacy",
  "playbook": {
```

```
        "containment": "Issue cease-and-desist orders; request data deletion.",
        "rootCauseAnalysis": "Investigate data scraping methods and sources.",
        "communicationProtocol": "Notify regulatory bodies and affected platforms.",
        "complianceChecks": "Verify against GDPR and relevant national regulations.",
        "recoveryAndMitigation": "Implement technical barriers to prevent future scraping."
    }
}
```

## *B. Traceability and Audit Log Format*

To enhance traceability and auditability, a proposed format for a concrete traceability audit log is provided below:

```
{
    "logId": "log_2025_00321",
    "timestamp": "2025-10-10T11:00:00Z",
    "incidentInput": {
        "source": "user_input",
        "text": "Clearview AI scraped public photos..."
    },
    "processingChain": {
        "module_2_output": {
            "assignedCategory": "Privacy",
            "confidenceScore": 0.99
        },
        "module_3_input": {
            "prompt": "Playbook for: large-scale data scraping..." }
    },
    "playbookOutput": {
        "playbookId": "pbk_2025_0789",
        "content": {
            "containment": "Issue cease-and-desist orders...",
            "rootCauseAnalysis": "Investigate data scraping methods...",
            "communicationProtocol": "Notify regulatory bodies...",
            "complianceChecks": "Verify against GDPR and relevant...",
            "recoveryAndMitigation": "Implement technical barriers..." }
    },
    "systemInfo": {
        "modelVersion": "LLaMA-3B-finetuned-v1.2" }
}
```